\documentclass[10pt,conference]{IEEEtran}
\IEEEoverridecommandlockouts
\usepackage{amsfonts}
\usepackage{bbm}
\usepackage{lettrine}
\usepackage{pdfcomment}

\usepackage{ifpdf}

\usepackage{xcolor}
\usepackage{soul}
\usepackage{cite}
\usepackage{balance}
\usepackage{hyperref}

\hypersetup{colorlinks,linkcolor={black},citecolor={black},urlcolor={black}}

\ifCLASSINFOpdf
   \usepackage[pdftex]{graphicx}
\else
   \usepackage[dvips]{graphicx}
\fi
\usepackage{color}
\usepackage{amsmath}
\usepackage{amsthm}
\usepackage{bm}
\newtheorem{thm}{Theorem}

\DeclareMathOperator*{\argmax}{arg\,max}

\usepackage[linesnumbered,ruled,vlined]{algorithm2e}
\let\oldnl\nl
\newcommand{\nonl}{\renewcommand{\nl}{\let\nl\oldnl}}
\SetKwInput{KwInput}{Input}
\SetKwInput{KwOutput}{Output}

\usepackage{algorithmicx, algpseudocode}
\usepackage{diagbox}
\usepackage{array}

\usepackage{array}
\usepackage{fixltx2e}

\usepackage{stfloats}
\usepackage{url}

\usepackage{newtxtext,newtxmath}

\usepackage{pifont}
\usepackage{makecell}

\def\BibTeX{{\rm B\kern-.05em{\sc i\kern-.025em b}\kern-.08em
    T\kern-.1667em\lower.7ex\hbox{E}\kern-.125emX}}
\begin{document}

\title{Open RAN-Enabled Vehicular Edge Computing with Dual-Timescale Robust Offloading
}

\author{\IEEEauthorblockN{Mohsen Tajallifar}
\IEEEauthorblockA{
\textit{Qatar University}\\
Doha, Qatar \\
mohsen.tajallifar@qu.edu.qa}
\and
\IEEEauthorblockN{Nizar Zorba}
\IEEEauthorblockA{
\textit{Qatar University}\\
Doha, Qatar \\
nizarz@qu.edu.qa}
\and
\IEEEauthorblockN{Hamid Saeedi}
\IEEEauthorblockA{
\textit{University of Doha for}\\ \textit{Science and Technology}\\
Doha, Qatar \\
hamid.saeedi@udst.edu.qa}
\and
\IEEEauthorblockN{Nader Mokari}
\IEEEauthorblockA{
\textit{Tarbiat Modares University}\\
Tehran, Iran \\
nader.mokari@modares.ac.ir}
\thanks{This work was supported by Qatar Research Development and Innovation Council (QRDI) under grant 
ARG01-0511-230129.}
}

\maketitle
\begin{abstract}
Vehicular edge computing (VEC) is a critical enabler of low-latency and computation-intensive vehicular applications by offloading tasks from vehicles to edge servers. However, the dynamic nature of vehicular networks introduces significant uncertainty in task characteristics and network conditions. This paper proposes a robust task offloading scheme for VEC within the open radio access network (O-RAN) architecture. The proposed scheme integrates large-timescale computational resource allocation (CRA) with small-timescale task partitioning and radio resource allocation (RRA) using O-RAN's hierarchical control framework. Our scheme minimizes the network-wide resources under latency constraints that are subjected to demand uncertainty. We employ the cutting-set method to address the demand uncertainty in the large-timescale CRA. We obtain a closed-form solution to the optimal task partitioning problem and provide a heuristic approach for the small-timescale RRA. Simulation results show that the small-timescale RRA succeeds to counteract the demand uncertainty at the large-timescale CRA, that is, no outage occurs when demands are in the assumed uncertainty set, whereas the non-robust scheme exhibits as high as $50\%$ outage probability. Moreover, our slotted scheme consumes about $50 \%$ less bandwidth than the conventional non-slotted robust solution.
\end{abstract}


\begin{IEEEkeywords}
Vehicular edge computing, task offloading, demand uncertainty, mixed-timescale optimization, robust optimization
\end{IEEEkeywords}

%
\IEEEpeerreviewmaketitle

\section{Introduction}\label{introduction_sec}\noindent
Vehicular networks enable intelligent transportation systems by enhancing road safety and traffic efficiency. They support safety-critical applications, traffic management, and infotainment through communication between vehicles, infrastructure, and pedestrians \cite{clancy2024wireless, parvini2023aoi}. Applications like autonomous driving, real-time video analytics, and augmented reality require both intensive computation and ultra-low latency, as delays can cause catastrophic outcomes in safety-critical scenarios. However, vehicles' limited computational capabilities challenge these requirements \cite{luo2025joint}.

Vehicular edge computing (VEC) addresses these challenges \cite{abedi2024low} by using edge servers deployed at roadside units (RSUs) and base stations (BSs) to provide low-latency, computation-intensive services. Offloading tasks to edge servers reduces latency and enhances computational capacity.

Task offloading is key to in VEC \cite{chang2020offloading, yang2025service, tan2022decentralized, tajallifar2021energy, abbas2024efficient}, with strategies including: a) binary offloading, wherein tasks are processed fully locally or offloaded \cite{yang2025service, chang2020offloading}, b) pure offloading, wherein tasks are entirely offloaded \cite{tan2022decentralized, tajallifar2021energy}, and c) partial offloading, wherein tasks split between local and edge processing \cite{abbas2024efficient}.

The performance of vehicular applications depends on the experienced latency. Specifically, standards define a maximum latency for each application \cite{3gppV2X, 3gppenhanced}. Therefore, task completion must occur within the specified value to ensure safe vehicle operation. Task offloading is often performed for latency minimization \cite{chang2020offloading, yang2025service} or joint latency-energy minimization \cite{tan2022decentralized, abbas2024efficient}. However, latency minimization does not guarantee that each task is completed within the acceptable latency. Additionally, energy constraints are less stringent compared to those of cellular mobile devices. Instead, service providers aim to minimize network-wide resource consumption, such as air interface bandwidth and VEC server computational capacity. Thus, a practical task offloading scheme minimizes network-wide resource consumption while ensuring task completion within acceptable bounds.

Conventional schemes assume task characteristics (data size, computation needs, deadlines) are fully known, which is unrealistic in dynamic vehicular environments. Continuous applications generate periodic tasks during motion, preventing perfect knowledge in advance \cite{chang2020offloading}. Also, computational resource allocation (CRA) occurs over large timescales due to time-consuming virtual machine (VM) setup/reconfiguration \cite{xia2018power, tang2019systematic}, creating a mismatch with task dynamics that necessitates robust offloading schemes against tasks' characteristics.

To address uncertainty in task offloading, robust optimization is employed \cite{nguyen2021two}, ensuring reliable operation under worst-case conditions. However, this approach conservatively over-provisions CRs to guarantee deadlines, potentially leading to inefficient resource utilization when resources are constrained.

The conservativeness can be mitigated through radio resource allocation (RRA), which complements CRA. Since RRA adapts quickly to channel conditions, task characteristics are known during allocation. By dynamically adjusting RRs based on real-time conditions, offloading latency can be managed. For example, when CRs are scarce, additional RRs reduce the transmission time, maintaining task deadline despite CRA under uncertainty.

A fundamental challenge lies in the timescale mismatch between the long-term CRA and the short-term task partitioning and RRA. Effective solutions must incorporate mixed-timescale optimization.


We propose a robust, efficient task offloading scheme for vehicular networks using dual-timescale optimization: a central controller handles CRA, and a central unit (CU) in a cloud radio access network (C-RAN) architecture performs RRA. Vehicles optimize their associated task partitioning based on their local data. Our robust scheme shows no outage within the uncertainty set compared to $50\%$ for non-robust approaches, while using $50\%$ less bandwidth than non-slotted robust solutions.

\begin{figure} [t]
\centering
\includegraphics[width=8.5cm]{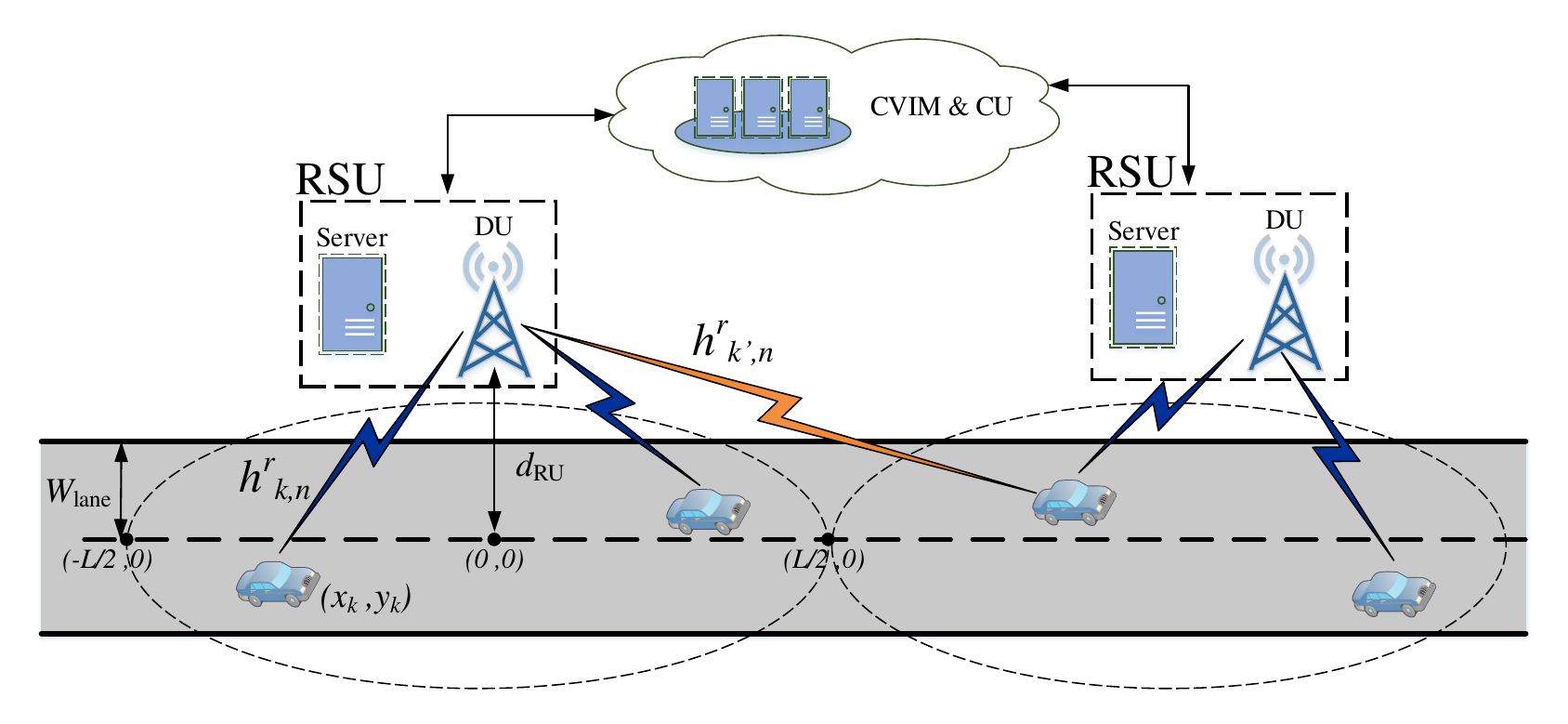}
\caption{The system model comprised of a number of RSUs controlled by a near-RT RIC and a non-RT RIC.}
\label{fig:sys_model}
\end{figure}
The paper is organized as follows. The system model is described in Section \ref{sec:system_model}. The mixed-timescale, and corresponding large-timescale and small-timescale optimization problems are formulated in Section \ref{sec:problem_statement}. Our method for large-timescale robust CRA is developed in Section \ref{sec:robust_cra} and our solution to the small-timescale problem for RRA and task partitioning is devised in Section \ref{sec:rra}. The proposed method is evaluated through computer simulations in Section \ref{sec:simulation}. Finally, the paper is concluded in Section \ref{sec:conclusion}.

\section{System Model}\label{sec:system_model}\noindent
In this section, we describe different parts of the vehicular network and their collaboration with edge servers for an efficient task offloading scheme.
\subsection{RAN Model}
\noindent
Fig. \ref{fig:sys_model} illustrates a set of vehicles \( \mathcal{K} = \{1, 2, \dots, K \} \) moving on a road segment served by multiple RSUs. Each RSU consists of a distributed unit (DU) for communication with vehicles, plus a VEC server for executing applications. DU $r$ serves a subset $\mathcal{K}_r \subset \mathcal{K}$. A CU controls DUs, coordinating RRA and interference management among vehicles. A central virtualized infrastructure manager (CVIM), collocated with the CU, handles large-timescale CRA.

\subsection{Task Model}
\noindent
Vehicles request applications from their associated VEC server via an uplink established by the CU. Each vehicle $k$ has an application \( \mathcal{S}_k \) that periodically generates tasks \( \{s_{k1}, s_{k2}, \dots \} \), where \( s_{kj} \) is the \( j^{\text{th}} \) task.
Each task is characterized by \( \langle D_{k,j}, \delta_k, T^{\rm dd}_k\rangle \), representing input data size, required CPU cycles per bit, and deadline.

Tasks are divisible into local and offloaded sub-tasks. Each vehicle determines the offloading ratio $\lambda_{k,j} \in [0,1]$, partitioning the task into a VEC server sub-task with size $\lambda_{k,j}D_{k,j}$ and local sub-task with size $(1-\lambda_{k,j})D_{k,j}$.


\subsection{Uncertainty Model}
\noindent
When a vehicle requests an application, the CVIM allocates VEC server resources and configures a VM, a time-consuming process \cite{xia2018power, tang2019systematic}. 
VMs are reconfigured every \( T_{\rm c} = N_{\rm g} T_{\rm g} \) seconds, making exact task characteristics unknown during CRA. However, ranges can be estimated based on application type. The data size lies within
\begin{multline}\label{eq:uncertainty_set}
\mathcal{D} = \bigg\{D_{k,j} = \bar{D}_{k} + \alpha_{k,j} \widehat{D}_{k},\quad \alpha_{k,j} \in [-1, 1], \forall k,j;\\
\quad \sum_{k=1}^K |\alpha_{k,j}| \le \Gamma, \forall j\bigg\},
\end{multline}
where $\bar{D}_{k}$ is the nominal data size, $\widehat{D}_{k}$ the maximum deviation, and $\Gamma \in [0, K]$ the uncertainty budget. When $\Gamma = K$, we have maximum uncertainty (box uncertainty), while $\Gamma = 0$ means no uncertainty.
\subsection{Vehicle Motion Model}
\noindent
As shown in Fig. \ref{fig:sys_model}, each RSU covers a road segment of length \( L \) with \( N_{\rm lane} \) lanes (width \( W_{\rm lane} \) each). Vehicles are equipped with global positioning system receivers for location tracking. Vehicle \( k \)'s position \( (x_k, y_k) \) has \( x_k \in [-L/2, L/2] \) (uniformly distributed) and fixed \( y_k \) during offloading (no lane changes). The DU at \( (x_r, d_{\rm DU}) \) maintains constant distance \( d_{k,r} = \sqrt{(x_k - x_r)^2 + (y_k - d_{\rm DU})^2 + H_{\rm DU}^2} \) to vehicle \( k \) within each \( T_{\rm g} \) interval, where \( H_{\rm DU} \) is the DU height.

\subsection{Communication Model}
\noindent
When task \( s_{k,j} \) is generated, vehicle \( k \) transmits it via OFDMA uplink. 
For each task, the CU allocates sub-carriers using binary variable \( q_{k,n}(t) \). Each sub-carrier serves at most one vehicle per DU (no intra-cell interference), but inter-cell interference may occur. The achievable rate is
\begin{multline}\label{eq:inst_rate}
R_k(t) =\sum_{n = 1}^{N_{\rm sc}} B_{\rm sc} \log_2 \bigg( 1 + \\
\frac{P_{\rm sc}q_{k,n}(t) d_{k,r}^{-\alpha_{\rm PL}} g_{k,n}^r(t)}{N_0 B_{\rm sc} + \sum_{k'\in \mathcal{K}/\mathcal{K}_r}P_{\rm sc}q_{k',n}(t)d_{k',r}^{-\alpha_{\rm PL}}g_{k',n}^r(t)} \bigg),
\end{multline}
where \( B_{\rm sc} \), \( N_{\rm sc} \), \( P_{\rm sc} \), \( \alpha_{\rm PL} \), \( g_{k,n}^r(t) \), and \( N_0 \) represent sub-carrier bandwidth, count, power, path-loss exponent, fading coefficient, and noise density, respectively. Sub-carrier allocation constraints are
\begin{equation} \label{eq:carrier}
\sum_{k\in \mathcal{K}_r} \sum_{n = 1}^{N_{\rm sc}} q_{k,n}(t) \leq N_{\rm sc}, \quad \forall r, \forall t.
\end{equation}
\begin{equation} \label{eq:carrier_cell}
\sum_{k \in \mathcal{K}_r} q_{k,n}(t) \leq 1, \quad \forall n, \forall r, \forall t.
\end{equation}


\subsection{Computation Model}
\noindent
The offloaded sub-task is executed on a VEC server VM with resources \( f_k^{\rm vec} \) allocated by the CVIM. The execution delay is $T_{k,j}^{\rm vec} = \lambda_{k,j}\frac{\delta_k D_{k,j}}{f_k^{\rm vec}}$, and CRA must satisfy
\begin{equation} \label{eq:capacity}
\sum_{k\in \mathcal{K}_r} f_k^{\rm vec} \leq C_{\rm max}, \forall r
\end{equation}
where \( C_{\rm max} \) is the total VEC server capacity. The local sub-task is executed on the vehicle's on-board unit (\( f_k^{\rm loc} \)) with delay $T_{k,j}^{\rm loc} = (1-\lambda_{k,j})\frac{\delta_k D_{k,j}}{f_k^{\rm loc}}$.
\subsection{Latency Model}
\noindent
Total offloading latency combines uplink transmission \( T^{\rm u}_{k,j} \) and VEC execution \( T^{\rm vec}_{k,j} \). The uplink latency is $T^{\rm u}_{k,j} = \frac{\lambda_{k,j} D_{k,j}}{R_k(jN_{\rm g})}$.
The downlink transmission delay is negligible due to smaller output data size and higher DU power. Thus, total offloading delay is \( T^{\rm u}_{k,j} + T^{\rm vec}_{k,j} \), and total task execution latency is \(\max \{ T^{\rm u}_{k,j} + T^{\rm vec}_{k,j}, T^{\rm loc}_{k,j}\}\).
\subsection{Cost Model}
\noindent
We minimize resource consumption by combining bandwidth and computational costs
\begin{equation}\label{eq:objective_resource}
\mathcal{C}(t) = \gamma\sum_{k = 1}^K \sum_{n = 1}^{N_{\rm sc}} q_{k,n}(t) + (1-\gamma)\sum_{k = 1}^K f_k^{\rm vec},
\end{equation}
where $\gamma \in (0,1)$ is a weight.
\section{Problem Statement}\label{sec:problem_statement}
\noindent
Our objective is to determine the optimal RRA and task partitioning ratio every $T_{\rm g}$ seconds, and the optimal CRA every $T_{\rm c}$ seconds, by minimizing the resource consumption while keeping the worst-case latency of all tasks under the deadline in the presence of demand uncertainty.

The optimization problem is formulated as follows
\begin{equation}\label{eq:joint_problem}
    \begin{aligned}
\underset{\{q_{k,n}(t)\}, \{f_k^{\rm vec}\},\{\lambda_k(t)\}}{\min} \qquad\qquad\qquad\qquad\qquad\qquad\qquad &\hspace{-10em}\mathcal{C}(t) \\        
\text{subject to}\qquad\qquad\qquad\qquad\qquad\qquad\qquad\qquad&\\\qquad\begin{cases}
\max \, \left\{ T^{\rm u}_{k,j} + T^{\rm vec}_{k,j}, \, T^{\rm loc}_{k,j}\right\}\le T_k^{\rm dd}, \, \forall k,j, \,\forall \big\{D_k\big\} \in \mathcal{D}\\
 \eqref{eq:carrier}, \eqref{eq:carrier_cell}, \eqref{eq:capacity},
\end{cases}
    \end{aligned}
\end{equation}
where $\lambda_k(t) = \lambda_{k,j}, \forall t \in [jN_{\rm g}, (j+1)N_{\rm g}-1]$, meaning the task partitioning variable remains fixed during each time slot but may change across intervals. This problem involves large-timescale CRA by the CVIM, and
small-timescale task partitioning and RRA by vehicles and DUs, respectively. To handle these mixed timescales, we first solve the large-timescale optimization, then address the small-timescale problem.
\subsection{Large-Timescale Optimization}\noindent
The CVIM performs CRA every $T_{\rm c}$ seconds. Since CRA depends on task partitioning and RRA that are influenced by fast-varying channel conditions (unknown during CRA), we use ergodic rates instead of instantaneous rates. While instantaneous rates may occasionally be lower, this is unlikely to cause latency violations as the system is designed for worst-case data sizes. Using worst-case rates would lead to overly conservative allocations.

We define hypothetical optimization variables $\bar{q}_{k,n}$ for sub-carrier allocation and $\bar{\lambda}_k$ for task partitioning that remain constant at the large timescale. The ergodic uplink rate is
\begin{multline}\label{eq:ergodic_rate}
\bar{R}_k = \sum_{n = 1}^{N_{\rm sc}} B_{\rm sc} \mathbb{E}_g\bigg\{\log_2 \bigg( 1 + \\
\frac{P_{\rm sc}\bar{q}_{k,n} d_{k,r}^{-\alpha_{\rm PL}} g_{k,n}^r(t)}{N_0 B_{\rm sc}+ \sum_{k'\in \mathcal{K}/\mathcal{K}_r}P_{\rm sc}\bar{q}_{k',n}d_{k',r}^{-\alpha_{\rm PL}}g_{k',n}^r(t)} \bigg)\bigg\}.
\end{multline}

The large-timescale optimization problem is
\begin{equation}\label{eq:large_problem}
    \begin{aligned}
    \underset{\{\bar{q}_{k,n}\}, \{f_k^{\rm vec}\}, \{\bar{\lambda}_k\}}{\min} \qquad\qquad\qquad\qquad\qquad\qquad\qquad &\hspace{-10em} \gamma\sum_{k = 1}^K \sum_{n = 1}^{N_{\rm sc}}\, \bar{q}_{k,n} + (1-\gamma)\sum_{k = 1}^K f_k^{\rm vec}\\        
\text{subject to}\qquad\qquad\qquad\qquad\qquad\qquad\qquad\qquad&\\\qquad\begin{cases}
\bar{\lambda}_k \left(\frac{D_k}{\bar{R}_k} + \delta_k \frac{D_k}{f_k^{\rm vec}}\right) \le T_k^{\rm dd}, \, \forall k, \,  \{D_{k}\} \in \mathcal{D}\\
 \left(1 - \bar{\lambda}_k\right) \delta_k \frac{D_k}{f_k^{\rm loc}} \le T_k^{\rm dd}, \, \forall k, \, \{D_{k}\} \in \mathcal{D}\\
 \eqref{eq:carrier}, \eqref{eq:carrier_cell}, \eqref{eq:capacity}.
    \end{cases}
    \end{aligned}
\end{equation}

After solving, the CVIM sends the CRA results ($f_k^{\rm vec}$) to VEC servers, where their VMs are configured accordingly.
\subsection{Small-Timescale Optimization}\noindent
Upon generation of each task every $T_{\rm g}$ seconds, vehicles send their task characteristics to the CU. Meanwhile, each vehicle computes its optimal task partitioning ratio. With task characteristics and $f_k^{\rm vec}$ values at hand, the CU performs RRA by solving the small-timescale problem and sends the results to DUs to accordingly establish the uplinks.
The small-timescale optimization problem is
\begin{equation}\label{eq:mixed_problem}
    \begin{aligned}
    \underset{\{q_{k,n}(t)\}, \{\lambda_k(t)\}}{\min} \quad & \sum_{k = 1}^K \sum_{n = 1}^{N_{\rm sc}}\, q_{k,n}(t) \\        
 \text{subject to} \quad & \begin{cases} 
T^{\rm u}_{k,j} + T^{\rm vec}_{k,j} \le T_k^{\rm dd}, \quad \forall k , j\\
 T^{\rm loc}_{k,j} \le T_k^{\rm dd}, \quad \forall k , j\\
\eqref{eq:carrier}, \eqref{eq:carrier_cell}.
\end{cases}
    \end{aligned}
\end{equation}
\section{Robust CRA}\label{sec:robust_cra}
\noindent 
This section develops a scheme for large-timescale robust CRA by solving problem \eqref{eq:large_problem}, which is non-convex due to variable coupling and the non-convexity of the ergodic rate with respect to \(\bar{q}_{k,n}\).

The optimization problem \eqref{eq:large_problem} can be efficiently solved using the cutting-set method, which transforms uncertain constraints into deterministic constraints by sampling worst-case scenarios from the uncertainty set \cite{mutapcic2009cutting}. The procedure begins by solving a nominal version using only nominal data sizes. The solution is then checked for constraint violations against worst-case data sizes. If violations exceed a tolerance, corresponding constraints are added and the process repeats until convergence, as proven in \cite{mutapcic2009cutting}.

In iteration \(i\), the cutting-set method solves \eqref{eq:large_problem}, with the sampled versions of $\mathcal{D}$ as
\(\widetilde{\mathcal{D}}^{(i)}_{\rm vec}\) and \(\widetilde{\mathcal{D}}^{(i)}_{\rm loc}\) containing worst-case data sizes for VEC and local computing latencies, respectively. The solution provides \(\{\bar{q}_{k,n}^{(i)}\}, \{f_k^{{\rm vec}, (i)}\}, \{\bar{\lambda}_k^{(i)}\}\). 

Due to dependencies in the polyhedral uncertainty set \eqref{eq:uncertainty_set}, we find worst-case data sizes by maximizing the sum of latency constraints
\begin{equation}\label{eq:worst-case_vec}
\{\widetilde{D}_k^{{\rm vec},(i)}\} = \underset{ \forall D_{k} \in \mathcal{D}}{\argmax} \,\sum_{k = 1}^K \, \bar{\lambda}_k^{(i)}\left( \frac{D_k}{\bar{R}_k^{(i)}} + \delta_k \frac{D_k}{f_k^{{\rm vec},(i)}}\right),
\end{equation}
\begin{equation}\label{eq:worst-case_loc}
\{\widetilde{D}_k^{{\rm loc},(i)}\} = \underset{ \forall D_{k} \in \mathcal{D}}{\argmax} \,\sum_{k = 1}^K \, \left(1 - \bar{\lambda}_k^{(i)}\right) \delta_k \frac{D_k}{f_k^{{\rm loc},(i)}}.
\end{equation}
Convergence occurs when violations are below tolerance \(V^{\rm tol}\)
\begin{equation}\label{eq:vec_tolerance}
\sum_{k = 1}^K \, \bar{\lambda}_k^{(i)} \left(\frac{\widetilde{D}_k^{{\rm vec},(i)}}{\bar{R}_k^{(i)}} + \delta_k \frac{\widetilde{D}_k^{{\rm vec},(i)}}{f_k^{{\rm vec},(i)}}\right) - \sum_{k = 1}^K \, T_k^{\rm dd} \le V^{\rm tol},
\end{equation}
\begin{equation}\label{eq:loc_tolerance}
\sum_{k = 1}^K \, \left(1 - \bar{\lambda}_k^{(i)}\right) \delta_k \frac{\widetilde{D}_k^{{\rm loc},(i)}}{f_k^{{\rm loc},(i)}} - \sum_{k = 1}^K \, T_k^{\rm dd} \le V^{\rm tol}.
\end{equation}

Algorithm \ref{alg:cutting_set} summarizes the cutting-set method, requiring solutions to \eqref{eq:large_problem}, \eqref{eq:worst-case_vec}, and \eqref{eq:worst-case_loc}.

\begin{algorithm}[t!]
\begin{small}
	\label{alg:cutting_set}
	\DontPrintSemicolon
	\KwInput{
		$\widetilde{\mathcal{D}}^{(0)}_{\rm vec} = \{\bar{D}_k\}$, $\widetilde{\mathcal{D}}^{(0)}_{\rm loc} = \{\bar{D}_k\}$, $V^{\rm tol}$, $i = 0$
	}
	\Repeat{Both \eqref{eq:vec_tolerance} and \eqref{eq:loc_tolerance} are true}{			
		$i=i+1$\\
		Solve \eqref{eq:large_problem} and return $\{\bar{q}_{k,n}^{(i)}\}$, $\{f_k^{{\rm vec}, (i)}\}$, $\{\bar{\lambda}_k^{(i)}\}$\\
		Solve \eqref{eq:worst-case_vec} and \eqref{eq:worst-case_loc}, and return $\{\widetilde{D}_k^{{\rm vec},(i)}\}$ and $\{\widetilde{D}_k^{{\rm loc},(i)}\}$\\
		\If{\eqref{eq:vec_tolerance} is false}{
		$\widetilde{\mathcal{D}}^{(i)}_{\rm vec} = \widetilde{\mathcal{D}}^{(i-1)}_{\rm vec} \cup \{\widetilde{D}_k^{{\rm vec},(i)}\}$
		}
		\If{\eqref{eq:loc_tolerance} is false}{
		$\widetilde{\mathcal{D}}^{(i)}_{\rm loc} = \widetilde{\mathcal{D}}^{(i-1)}_{\rm loc} \cup \{\widetilde{D}_k^{{\rm loc},(i)}\}$
		}
	}
	\KwOutput{$\{f_k^{{\rm vec}, (i)}\}$}
	\caption{Cutting-set method for Solving \eqref{eq:large_problem}}
\end{small}
\end{algorithm}
\subsection{Solving \eqref{eq:large_problem}}
\noindent
The sampled version of \eqref{eq:large_problem} is uncertainty-free, but still is challenging due to coupling variables and the non-convexity of the ergodic rate with respect to $\bar{q}_{k,n}$. To make \eqref{eq:large_problem} tractable, we decouple \( \bar{q}_{k,n}\) from \( f_k^{\rm vec} \) by introducing an auxiliary variable $\varphi_k$. Specifically, we rewrite \eqref{eq:large_problem} equivalently as
\begin{equation}\label{eq:large_decoupled}
    \begin{aligned}
    \underset{\{\bar{q}_{k,n}\}, \{f_k^{\rm vec}\}, \{\bar{\lambda}_k\}, \{\varphi_k\}}{\min}\qquad\qquad\qquad\qquad\qquad\qquad\qquad\quad &\hspace{-13em}\gamma\sum_{k = 1}^K \sum_{n = 1}^{N_{\rm sc}}\, \bar{q}_{k,n} + (1-\gamma)\sum_{k = 1}^K f_k^{\rm vec}\\        
\text{subject to}\qquad\qquad\qquad\qquad\qquad\qquad\qquad\qquad&\\\qquad\begin{cases}
\bar{\lambda}_k D_k \left(\varphi_k + \frac{\delta_k }{f_k^{\rm vec}}\right) \le T_k^{\rm dd}, \forall k, \, \big\{D_{k}\big\} \in \widetilde{\mathcal{D}}^{(i)}_{\rm vec},\\
\frac{1}{\bar{R}_k} \le \varphi_k, \quad \forall k,\\
\text{Other constraints in \eqref{eq:large_problem}.}
    \end{cases}
    \end{aligned}
\end{equation}

\begin{thm}\label{thm:lambda}
Both latency constraints of problem \eqref{eq:large_decoupled} are active at the optimal solution point $\{\bar{\lambda}_k^\star\}$, $\{\varphi_k^\star\}$, and $\{f_k^{{\rm vec}, \star}\}$.
\end{thm}
\begin{proof}
Omitted due to space limitation.
\end{proof}
According to Theorem \ref{thm:lambda}, we obtain the optimal task partitioning variable as
\begin{equation}\label{eq:lambda_large}
\bar{\lambda}_k^\star = \max\left\{0 , 1- \frac{T_k^{\rm dd}f_k^{\rm loc}}{ D_k \delta_k}\right\}.
\end{equation}

Having obtained the $\bar{\lambda}_k^\star$, we now address the the non-convexity of the ergodic rate. To find the expected value of the achievable data rate, we note that the channels in vehicular networks typically have a dominant line-of-sight (LoS) component, characterized by the K-factor of the Rician distribution. When the K-factor is large, the probability distribution function is centered around its mean value. Besides, the rate expression in \eqref{eq:ergodic_rate} is a function of the distance between vehicles and the RSU $r$, which varies every $T_{\rm g}$. Therefore, we consider the average rate over various task generation periods. Overall, we get the average approximated rate as
\begin{multline}\label{eq:rate_average}
\widetilde{R}_k = \frac{1}{N_{\rm g}}\sum_{m = 0}^{N_{\rm g}-1}\sum_{n = 1}^{N_{\rm sc}} B_{\rm sc} \log_2 \bigg( 1 +\\
\frac{P_{\rm sc}\bar{q}_{k,n} d_{k,r}^{-\alpha_{\rm PL}}(mT_{\rm g}) \bar{g}}{N_0 B_{\rm sc}+ \sum_{k'\in \mathcal{K}/\mathcal{K}_r}P_{\rm sc}\bar{q}_{k',n}d_{k',r}^{-\alpha_{\rm PL}}(mT_{\rm g})\bar{g}} \bigg),
\end{multline}
where \[d_{k,r}(mT_{\rm g})=\sqrt{(x_k^{(0)} + mT_{\rm g} v_k -  x_r)^2 + (y_k - d_{\rm RU} )^2 + H_{\rm RU}^2}\] is the distance between vehicle $k$ and RSU $r$ in task generation period $m$, $\bar{g} = \mathbb{E}_g\{g_{k',n}^r(t)\} = \mathbb{E}_g\{g_{k,n}^r(t)\}$ is the average of small fading channel and is given by $\bar{g} = \sqrt{\frac{\pi}{4(K_{\rm f} + 1)}}\mathcal{L}_{1/2}(-K_{\rm f})$, and $\mathcal{L}_{1/2}(.)$ is the Laguerre function.

The problem \eqref{eq:large_decoupled} remains non-convex due to non-concavity of the rate expression in \eqref{eq:rate_average} w.r.t $\bar{q}_{k,n}$. We convexify \eqref{eq:large_decoupled} by relaxing the binary constraints to $0 \le \bar{q}_{k,n} \le 1$, and by employing the convex-concave procedure (CCP), an iterative approach that updates a concave approximation of the rate expression as the difference of two $\log(.)$ functions \cite{lipp2016variations}. In each iteration, CCP linearizes the second $\log(.)$ function. Therefore, a concave approximation of \eqref{eq:rate_average} is obtained because the sum of $\log(.)$ and linear functions is concave. The details of CCP are omitted due to space limitation.

\subsection{Solving \eqref{eq:worst-case_vec} and \eqref{eq:worst-case_loc}}
\noindent
After solving \eqref{eq:large_problem}, we require the solution of \eqref{eq:worst-case_vec} and \eqref{eq:worst-case_loc}. From the \eqref{eq:uncertainty_set}, we rewrite \eqref{eq:worst-case_vec} as
\begin{equation}\label{eq:vec_worst-case}
    \begin{aligned}
    \underset{\alpha_k}{\max} \quad & \qquad \sum_{k = 1}^K \left(\bar{D}_k + \alpha_k \widehat{D}_k\right)\theta_k^{(i)}\\        
    \text{subject to}  & \quad\quad \begin{cases}           
-1\le \alpha_k\le 1, \forall k\\
\sum_{k = 1}^K \, |\alpha_k| \le \Gamma,\\
    \end{cases}
    \end{aligned}
\end{equation}
where $\theta_k^{(i)} = \lambda_k^{(i)}\left(\frac{1}{\bar{R}_k^{(i)}}+\frac{\delta_k}{f_k^{{\rm vec},(i)}} \right)$.
\begin{thm}\label{thm:worst_case}
The optimal value of $\alpha_k$ is non-negative and the uncertainty budget constraint is active at the optimal solution point.
\end{thm}
\begin{proof}
The proof is omitted due to space limitation.
\end{proof}
According to Theorem \ref{thm:worst_case}, 
the problem \eqref{eq:vec_worst-case} can be transformed into a linear programming (LP) and solved either by LP solvers or based on the Karush–Kuhn–Tucker conditions.
\section{Sub-carrier Allocation And Task Partitioning}\label{sec:rra}
\noindent We solve \eqref{eq:mixed_problem} for sub-carrier allocation and task partitioning every $T_{\rm g}$ seconds.
\subsection{Task Partitioning}\noindent
Upon generation of tasks, vehicles send the characteristics to the CU, which allocates sub-carrier across various DUs. As with large-timescale optimization, the local processing latency constraint remains active, yielding
\begin{equation}
\lambda_k^\star(t) = \max\left\{0 \, ,\, 1 - \frac{T_k^{\rm dd}(t)f_k^{\rm loc}}{D_k(t)\delta_k}\right\}.
\end{equation}
Note that each vehicle has the required data for calculating the optimal task partitioning ratio. Therefore, task partitioning ratios are obtained in a distributed manner. Note also that CU is able to independently infer the optimal task partitioning  ratios.
\subsection{Sub-carrier Allocation}\noindent
With optimal task partitioning ratios at hand, CU allocates sub-carriers based on available channel state information. Based on discussions on large-timescale optimization, we similarly formulate the small-timescale optimization as

\begin{equation}\label{eq:mixed_problem_heuristic}
    \begin{aligned}
    \min_{\{q_{k,n}(t)\},\{\varphi_k(t)\}} &\quad \sum_{k = 1}^K \sum_{n = 1}^{N_{\rm sc}} q_{k,n}(t) \\        
 \text{s.t.} &\quad \begin{cases} 
\bar{\lambda}_k(t) D_k(t) \left(\varphi_k(t) + \frac{\delta_k }{f_k^{\rm vec}}\right) \le T_k^{\rm dd}, \quad \forall k,\\
\frac{1}{\varphi_k(t)} \le R_k(t), \quad \forall k,\\
\eqref{eq:carrier}, \eqref{eq:carrier_cell}
\end{cases}
    \end{aligned}
\end{equation}

This non-convex problem can be convexified via binary relaxation and CCP, and solved by conventional solvers with polynomial time complexity. After solving, the CU sends the results to DUs to establish uplinks according to allocated sub-carriers.
\begin{table}
\caption{Simulation Setup}
\label{tab:setup}
\centering
\begin{tabular}{cc|cc}
\hline
Parameter & Value & Parameter & Value\\
\hline
$K$ & $10$ & $N_{\rm sc}$ & $10$\\
$R$ & $2$ & $N_0$ & $-163$ dBm/Hz\\
$\bar{D}_k$ & $U(0.8,1.2)$ Mbits, $\forall k$ & $K_{\rm f}$ & $5$\\
$\widehat{D}_k$ & $0.1$ Mbits, $\forall k$ & $\alpha_{\rm PL}$ & $2.5$\\
$\Gamma$ & $5, 10$ & $L$ & $1$ Km\\
$\gamma$ & $0.9$ & $N_{\rm lane}$ & $4$\\
$T_{\rm s}$ & $10$ ms & $W_{\rm lane}$ & $10$ m\\
$T_{\rm g}$ & $250$ ms & $H_{\rm RU}$ & $20$ m\\
$T_{\rm c}$ & $2$ sec & $v_k$ & $U(15, 25)$ m/s\\
$f_k^{\rm loc}$ & $2$ GHz, $\forall k$ & $P_{\rm sc}$ & $23$ dBm\\
$C_{\rm max}$ & $20$ GHz & $B_{\rm sc}$ & $1$ MHz\\
\hline
\end{tabular}
\end{table}
\begin{figure} [t]
\centering
\includegraphics[width=8.5cm]{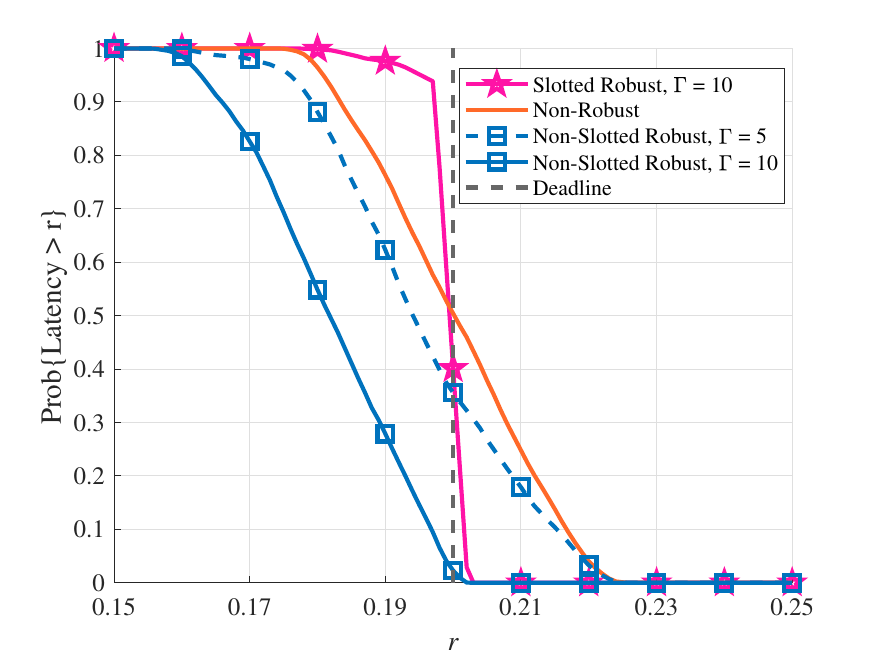}
\caption{CCDF of robust and non-robust solutions.}
\label{fig:ccdf_large}
\end{figure}
\begin{figure} [h!]
\centering
\includegraphics[width=8.5cm]{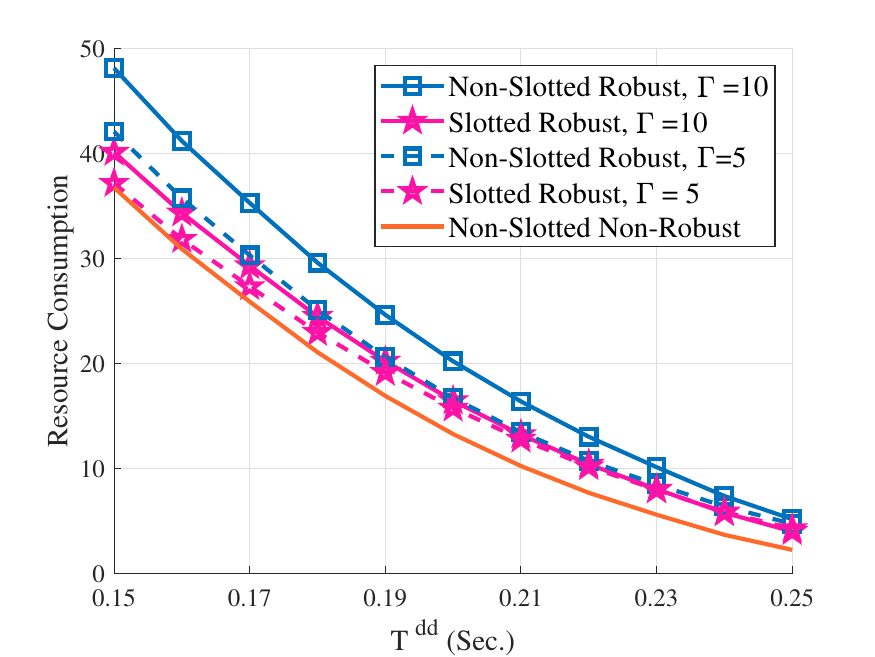}
\caption{Resource consumption vs. Tasks' deadline.}
\label{fig:resource_small}
\end{figure}
\section{Simulation Results}\label{sec:simulation}
\noindent We evaluate robust and non-robust schemes for robustness against demand uncertainty and resource consumption, with parameters in Table \ref{tab:setup}.

First, we compare robust and non-robust schemes against demand uncertainty. Fig. \ref{fig:ccdf_large} shows the complementary cumulative distribution function (CCDF) of non-slotted box-robust solution (\(\Gamma = 10\)), non-slotted polyhedral-robust solution (\(\Gamma = 5\)), non-robust solution (\(\Gamma = 0\)), and our slotted robust solution (\(\Gamma = 10\)). With deadlines set to 0.2 seconds and data sizes generated within the box uncertainty set, the box-robust method achieves zero outage probability (no latency violations), but the conservatism is evident in its unnecessarily low latency for many non-worst-case realizations. The polyhedral-robust solution shows some outages as some realizations fall outside its uncertainty set. The non-robust method performs worst with about $ 50\%$ outage probability. Our slotted robust solution also achieves zero outage probability without being conservative as achieved latencies are close to the deadline.


%

Fig. \ref{fig:resource_small} compares the resource consumption of various schemes. Our slotted robust schemes outperform the non-slotted robust ones. Moreover, higher level of uncertainty, i.e., larger $\Gamma$, results in higher resource consumption. All the robust schemes consume more resources than the non-robust scheme, which means that robustness comes at the cost of more resource usage.

\begin{figure} [h!]
\centering
\includegraphics[width=8.5cm]{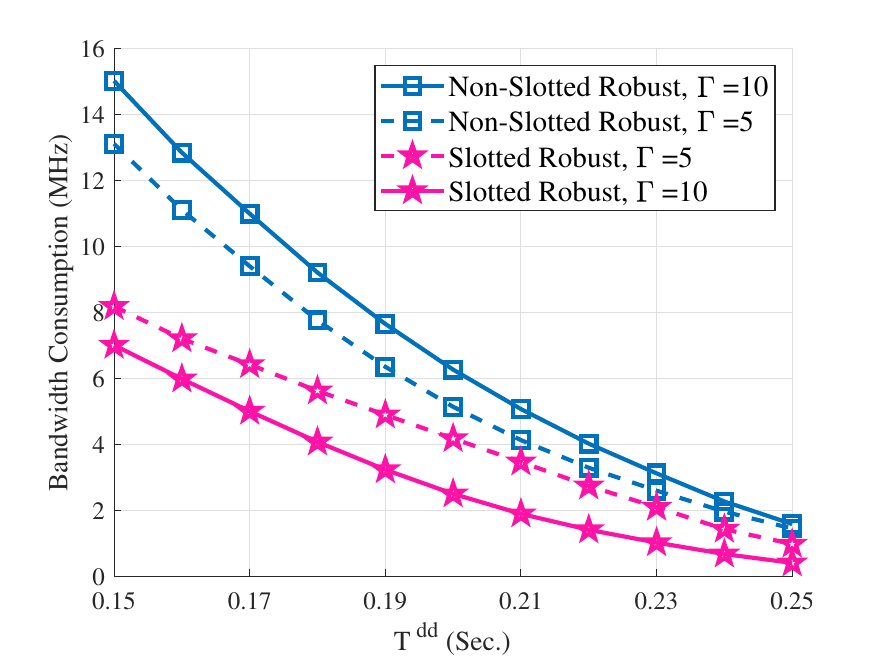}
\caption{Bandwidth consumption vs. Tasks' deadline.}
\label{fig:bandwidth_small}
\end{figure}

Since our slotted scheme performs RRA differently, we show the bandwidth consumption of various robust schemes to highlight the efficiency of the proposed scheme. Fig. \ref{fig:bandwidth_small} shows that our slotted robust scheme consumes lower bandwidth than the conventional non-slotted robust solution. Specifically, it consumes about $50 \%$ less bandwidth than the non-slotted robust scheme. Also, bandwidth consumption of slotted schemes decreases with $\Gamma$. Since robustness against higher levels of uncertainty necessitates more CR usage, our slotted scheme mitigates the conservatism by less RR usage, thereby preventing excessive resource consumption.



\section{Conclusion \& Future Works}\label{sec:conclusion}
In this paper, we proposed a mixed-timescale optimization framework for task offloading in vehicular networks. We performed large-timescale CRA to be robust against demand uncertainty, meeting latency deadlines even for maximum possible task sizes. A closed-form optimal task partitioning ratio was obtained by noting latency constraints are active at the optimal solution. Small-timescale RRA ensured each task received necessary data rates per time slot to meet latency constraints. Results showed the method's efficiency: our robust scheme exhibits no outage and the conservativeness of robust CRA is perfectly compensated by RRA. 

Future research directions include performance evaluation under realistic traffic models and practical V2X traces. Furthermore, incorporating a load balancing scheme would be beneficial to mitigate the limitations on edge computational resources that arise from worst-case optimization.
\ifCLASSOPTIONcaptionsoff
  \newpage
\fi



%
%
%

\bibliographystyle{ieeetr}
\balance
\bibliography{citation_v2x}{}

\end{document}